\documentclass[10pt]{extarticle}
\usepackage{amssymb,amsmath,multicol,titlesec,apacite,booktabs,tabto,url}
\usepackage{xcolor}

\usepackage[hmargin = 1in, vmargin = 1in]{geometry}

\usepackage[T1]{fontenc} 
\usepackage{mathptmx} 
\usepackage{listings}
\usepackage{color}

\usepackage[normalem]{ulem}
\newcommand{\stkout}[1]{\ifmmode\text{\sout{\ensuremath{#1}}}\else\sout{#1}\fi}

\usepackage{multicol}
\usepackage{enumitem}
\usepackage[smartEllipses]{markdown}

\definecolor{dkgreen}{rgb}{0,0.6,0}
\definecolor{gray}{rgb}{0.5,0.5,0.5}
\definecolor{mauve}{rgb}{0.58,0,0.82}

\usepackage[textsize=normalsize]{todonotes}

\usepackage[parfill]{parskip}
\usepackage{graphicx}
\usepackage[labelfont=bf]{caption}

\usepackage{titlesec} 
\titleformat{\section}[hang]{\fontsize{12pt}{1em}\selectfont \bfseries}{\thesection. }{0pt}{\centering \MakeUppercase}
\titleformat{\subsection}[hang]{\fontsize{11pt}{1em}\selectfont \bfseries}{\thesubsection}{5pt}{}
\titleformat{\subsubsection}[runin]{}{\thesubsubsection}{5pt}{} 
\titlespacing{\section}{0pt}{10pt}{10pt}
\titlespacing{\subsection}{0pt}{10pt}{0pt}
\titlespacing{\subsubsection}{0pt}{10pt}{0pt}	

\usepackage{fancyhdr}
\newcommand\thefontsize[1]{{#1 The current font size is: \f@size pt\par}}

\begin{document}

\begin{center}
\vspace{0.2in}
\noindent{\fontsize{14pt}{1em}\selectfont \textbf{Agentic System Identification for Buildings: \\Two Approaches}}\\[14pt]

{\fontsize{11pt}{1.2em}\selectfont
Elad MICHAEL\textsuperscript{1*}, Armando Mendoza SANCHEZ\textsuperscript{1}, Cary A. FAULKNER\textsuperscript{1}, Himanshu SHARMA\textsuperscript{1}, Yan CHEN\textsuperscript{1}, Draguna VRABIE\textsuperscript{1}
\\[11pt]
\textsuperscript{1} Pacific Northwest National Laboratory,\\
Richland, Washington, USA\\
\texttt{elad.michael@pnnl.gov}
\\[11pt]
* Corresponding Author
\\[33pt]
}
\end{center}

\section*{ABSTRACT}

System identification and control methods for buildings are well established, yet widespread deployment remains limited due to integration complexity and the need for specialized expertise. Recent advances in agentic artificial intelligence offer a potential pathway to automate the modeling workflow, reducing the effort required to develop high-quality building models from operational data. In this work, we evaluate two such agentic system identification strategies. In the first, we provide the agent with building datasets, a model validation routine, and high-level instructions, and task it with iteratively constructing and refining models over a fixed number of iterations. In the second, we equip the agent with an expert-developed system identification toolkit, guiding it to use established identification methods during model development. We compare the approaches on their produced model accuracy and cost, as well as investigating the influence of prompt design and agent reasoning capability on performance. Our results show that, given sufficient reasoning capacity and computational budget, agentic systems with no custom tools can achieve performance comparable to or exceeding agents with custom tooling. Beyond model accuracy, we evaluate the structure and documentation of agent-generated outputs and identify key considerations for their use in engineering practice. We discuss observed strengths, limitations, and failure modes, and propose recommended practices for integrating agentic workflows into building system modeling and control applications.

\section*{Nomenclature}
\begin{table}[h!]
\centering
\begin{tabular}{ll|ll|ll}
\toprule
AI & Artificial Intelligence & LLM & Large Language Model & VAV & Variable Air Volume \\
ID & In Distribution & OOD & Out of Distribution & RMSE & Root Mean Square Error\\
\bottomrule
\end{tabular}
\end{table}
\section{INTRODUCTION}

As agentic AI begins to impact engineering and building systems applications, researchers are actively grappling with how best to use these novel and powerful tools. We are in a period of rapid growth in the capability, investment, and use of these systems; consequently, it is both too soon and urgently important that we understand how they may affect engineering workflows and applied research. This work explores two styles of agentic interaction for solving challenging problems, with building system identification as the underlying use case.

There is not a well-defined standard for agentic AI, however, there is a core set of capabilities that differentiate it from generative AI or Large Language Models (LLMs): perception, tool use, memory, and autonomy~\cite{Stackpole_2026,aws_agentic,Stryker_agentic}. For perception, agents typically have a variety of methods to perceive their environment such as reading locally accessible files, processing images, or retrieving web-pages. Perception is a subset of the tools available to an agent, alongside capabilities such as file writing and code execution. Using these tools, agents actively maintain a persistent internal memory state which is shaped during operation and guides the agent's behavior. Finally, agents are autonomous, meaning they can operate over extended periods with minimal or no human intervention, whereas LLMs and generative AI models are typically single-input, single-output systems. Rather than an alternative to LLMs, agentic AI should be understood as a software architecture in which LLMs serve as core reasoning component. In addition, some agentic systems are composed of multiple interacting agents, commonly referred to as multi-agent systems. These systems enable agent specialization, targeted prompting, and improved context management, at the cost of increased orchestration complexity and computational overhead.
These capabilities are particularly relevant for engineering workflows that require iterative modeling, simulation, and data processing.

In the past two years, there has been rapid growth in the application of agentic AI to scientific workflows\footnote{See \url{https://gisaxs.com/index.php/Science_Agents#AI_Science_Systems} for a list of agentic Science Agents}, along with a corresponding increase in survey papers. In~\citeA{zheng2025automation}, the authors survey the use of LLMs in scientific workflows through a categorization of LLMs as Tools, Analysts, or Scientists. Similarly in~\citeA{zhou2025autonomous}, the scientific discovery process is decomposed into a pipeline with distinct phases, with each phase examined for its suitability for agentic AI integration. For a comprehensive survey of AI implementation in science, organized by subject area, see~\citeA{wei2025ai}. 

In this work, we focus on the application of agentic AI to a specific domain problem. However, there has been increasing interest in developing general-purpose scientific agents. Fully automated scientific discovery frameworks, including hypothesis generation, experimentation, analysis, writing, and self critique are presented in~\cite{lu2024ai,tang2025ai,ifargan2025autonomous}. These works explore variations in underlying reasoning models, as well as examples of the resulting research outputs. A scientific agent is also presented in~\cite{boiko2023emergent}, with the novel inclusion of a fluid handling robot in the loop for autonomous experimentation. While many other works exist in the literature, we highlight these publications for their thorough reporting of the quality of the resulting AI generated publications, examination of limitations, and consideration of how these systems may be responsibly developed and applied. For example, \citeA{boiko2023emergent} discusses the potential for autonomous experimentation agents to create harmful chemicals, and evaluates their framework's safety mechanisms against malicious requests.

Research on agentic approaches in buildings has largely focused on control systems, with limited attention to modeling, and minimal work integrating the two. For control applications, LLMs have been deployed as a natural language interface with classical control methods~\cite{michelon2025large,giudici2025generating,raghavan2025cost}. In~\citeA{hu2025autocontrol}, the authors use a multi-agent system to build an entire building management system of automatically tuned PID controllers from a Brick~\cite{brick} model of the building. On the modeling side, \citeA{zhang2025automatic} use agentic AI to build an EnergyPlus model directly from a text description of the building, and successfully deploy the platform on a test building at the National Renewable Energy Laboratory. Similarly, \citeA{xu2025development} creates files for EnergyPlus (through OpenStudio), but does so using a graph based multi-agent orchestration rather than a single agent owning the entire process. While not agentic, the authors in~\cite{jiang2024eplus} begin with a natural language description of the building and use a fine tuned LLM to generate EnergyPlus models. Finally, the authors in~\cite{jiang2026optagent} present an agentic framework embedded within the BESTOpt~\cite{jiang2026bestopt} platform, employing a multi-agent system with over a dozen agents and more than $70$ custom tools for building modeling, simulation, and control. This framework is recent, introduced in $2025$, and at the time of writing does not appear to be publicly available or open-source.

In this work, we focus on the application of agentic AI to building thermal modeling, with a focus on creating control oriented models. The previously discussed frameworks rely on EnergyPlus~\cite{crawley2001energyplus} models, which are the industry standard for high-fidelity simulation but are difficult to integrate into predictive control methods due to their computational burden. To address this, we focus on the development of black-box models that integrate readily into predictive control pipelines. In future work, we plan to examine the role of higher-fidelity, physics-informed models in agentic building modeling and control. Our contributions in this work are as follows:
\begin{itemize}
    \item A testing and validation framework for deploying agentic AI systems on building data.
    \item An ablation study of prompt design, reasoning requirements, and model complexity.
    \item A set of evaluation metrics, including computational cost, model performance, and qualitative measures of transparency and interpret-ability for human operators.
    \item Recommendations for the integration of agentic systems into research.
\end{itemize}

\section{METHODOLOGY}\label{sec:methodology}

It is worth noting that while agentic systems have been a subject of study for several decades, see~\citeA{bond1988readings} for a review almost 40 years old, the advent and incorporation of LLMs into agentic workflows has kicked off a re-examination of the "classical" definition of agentic systems. For a thorough mathematical approach to agentic classification, see~\citeA{buyya2026agentic}. In this work we simplify their taxonomy, defining an agent to be
\begin{enumerate}
    \item A large language model which takes as input a string and outputs a string.
    \item An internal memory state.
    \item A policy (typically a set of flags i.e. temperature, effort, etc).
    \item A set of tools for acting and observing the context in which the agent is embedded.
\end{enumerate}

Today there is little doubt that agentic systems can generate software and analyze non-trivial problems~\cite{deng2025swebenchproaiagents}. The question we address is not whether agentic AI can perform system identification, but rather:

\begin{itemize}
\item \textit{For a multi-step research problem, what can an agentic system achieve without custom tooling or fine-tuning?}
\item \textit{What level of prompt design is required to obtain reliable results?}
\item \textit{To what extent do custom tools improve agent performance?}
\end{itemize}

In addition, as researchers, we are typically focused not only on the resulting product but the methodology and choices made in order to create it. To this end, we add a final qualitative question: \textit{How can agentic systems be incorporated into a research workflow while preserving user understanding?}

While an agent consists of more than the underlying LLM reasoning model, in this work we characterize agents by a combination of the language model and effort setting (e.g., Opus (High) or Sonnet (Low)). This distinction highlights the differentiating factors between the agents which have the same tool sets and perception capabilities.


\subsection{Approach 1: Off the Shelf}\label{ssec:approach_1}
The first configuration we examine is an agentic AI system with no custom tooling or tuning, i.e., an “off-the-shelf” setup. In this configuration, the agent is able to write and execute code, allowing it to construct its own toolset. However, even in this setting, we provide a minimal set of guidelines and resources to ensure consistent experimentation and validation. Specifically, we provide the following within the agent’s workspace: (i) training, validation, and test\footnote{The full test dataset is not provided; only the first hour of zone temperature data is available.} datasets; (ii) a loading script that loads a trained model, performs autoregressive prediction of temperature evolution on a given test dataset, and saves the results; (iii) a validation script that generates plots and performance metrics comparing predicted and true data; and (iv) a text prompt.

The loading and validation script form an implicit contract with the agent. For example, the loading script imports the "HVACSysIdModel" class, which the agent must match in order for the loading and validation to work. Given the test prompt, and the assumptions made in the loading and validation script, the agent is free to create a model training pipeline, train models, evaluate performance on the validation set, iterate the model design, and save progress in whatever methods it chooses.

\subsection{Approach 2: Agent with Custom Tools}\label{ssec:approach_2}

In the previous approach, the agent served as both the decision maker and the code writer. In this approach, we instead place the agent within a preexisting thermal zone modeling framework, using it purely as a decision maker without code generation. This code base is designed to train and evaluate multi-zone building thermal models, incorporating physics-informed penalties in the form of gradient priors and synthetic data experiments. The files in the workspace may be broadly categorized as follows: (i) training, validation, and test$^1$ datasets; (ii) configuration files for setting up models and experiments; (iii) experiment tracking and result plotting utilities; (iv) model creation, training, and evaluation; and (v) a text prompt.

In this approach, the agent has more to understand before it can execute model training. It must understand how the code base works, how to use it to create models, and how to adapt the code base to meet the user's needs. However, it also means that the training, validation, plotting, experiment tracking, and general shape of the models are ``expert approved''. Plotting and experiment tracking are also handled consistently and reliably, using tools such as MLFlow~\cite{zaharia2018accelerating}. 

To run experiments with the custom tooling approach, we use the Claude Code extension in VSCode. Before each experiment, the hidden memory files stored in the home directory are deleted, so the agent begins with no memory of prior conversations. 

\section{Agent Configurations}\label{sec:configs}

For both approaches discussed in Section~\ref{sec:methodology}, we conduct an ablation study to evaluate the impact of LLM complexity, reasoning level, and prompt style on the resulting outputs.

\subsection{Prompting}
Prompting is the core of agentic guidance, and in this work we explore the impact of prompting on agents by analyzing three varieties of prompt. Each prompt\footnote{Full prompts used in this work are provided \url{https://github.com/EladMichael/agentic_sysid_prompts}.}, in its style, guides the agent to create and train a thermal building model, iterating and improving using the provided data, and communicate the results to the user in the form of a final report. We categorize prompt styles along a spectrum of specificity and constraint.

\paragraph{Prescriptive Prompt:} The prescriptive prompt specifies the agent’s actions in a sequential and highly detailed manner. For example, to prepare an espresso:
\begin{quote}
Begin by grinding the beans slightly finer than table salt. De-clump the espresso grounds in the basket, and tamp them with $100$ Newtons of force applied evenly. Lock the basket into the warmed head, and pull a small amount of water to pre-infuse the grounds. Finally, pull water in a 2:1 mass ratio of water:coffee.
\end{quote}

\paragraph{Intentional Prompt:} In contrast, the intentional prompt emphasizes goals and desired outcomes rather than explicit step-by-step instructions. For example:
\begin{quote}
Grind the beans for the best flavor and extraction in espresso. Prepare the grounds as a professional would, using the available tools. Pull the shot in a reproducible manner to ensure consistent results.
\end{quote}
We note that, in this example and in our application, the intentional prompt is significantly shorter than the prescriptive prompt and allows the agent greater interpretive freedom.

\paragraph{Minimal Prompt:} Finally, the minimal prompt provides only the essential instruction and constraints required to initiate the task. For example:
\begin{quote}
Make an espresso with the equipment provided.
\end{quote}

\subsection{Effort / Reasoning Level}

The introduction of “chain-of-thought” or reasoning models significantly improved large language model capabilities~\cite{wei2022chain}, and most current frontier agents incorporate some form of reasoning. In addition, many providers offer families of models with varying reasoning capability and “effort” configurations. In this work, we use the Anthropic family of models, specifically Haiku $4.5$, Sonnet $4.6$, and Opus $4.6$. Anthropic does not publicly disclose parameter counts or architectural details for these models, limiting direct comparison. However, public benchmarking~\cite{deng2025swebenchproaiagents} indicates increasing capability from Haiku to Sonnet to Opus, with corresponding differences in cost. Haiku $4.5$ does not provide configurable effort settings through the VSCode interface, while Sonnet $4.6$ and Opus $4.6$ are evaluated with both “Low” and “High” effort settings. Anthropic defines the “effort” setting as controlling token usage, with higher effort allocated to “...complex reasoning, difficult coding problems, [and] agentic tasks,” and lower effort intended for “...simpler tasks that require lower latency and cost, such as subagents.” These configurations allow us to examine the impact of both model capability and reasoning budget on agent performance.

\section{BUILDING DATA}

Our building dataset is generated using a high-fidelity office building system model, written using the Modelica Buildings library~\cite{wetter2014modelica} based on the United States Department of Energy prototype~\cite{DOERefBuild} in Chicago, Illinois. The building model has five zones: four perimeter zones surrounding a central ``core'' zone comprising a total floor area of 1664 $m^2$. The zones are each equipped with a variable air volume (VAV) box, equipped with reheat coils and dampers to control the airflow. Cooling is provided via a chilled water and heating is provided via hot water. More about the model can be found in~\cite{MBLVAVReheat}.

\begin{figure}[h!]
    \centering
    \includegraphics[width=1\linewidth]{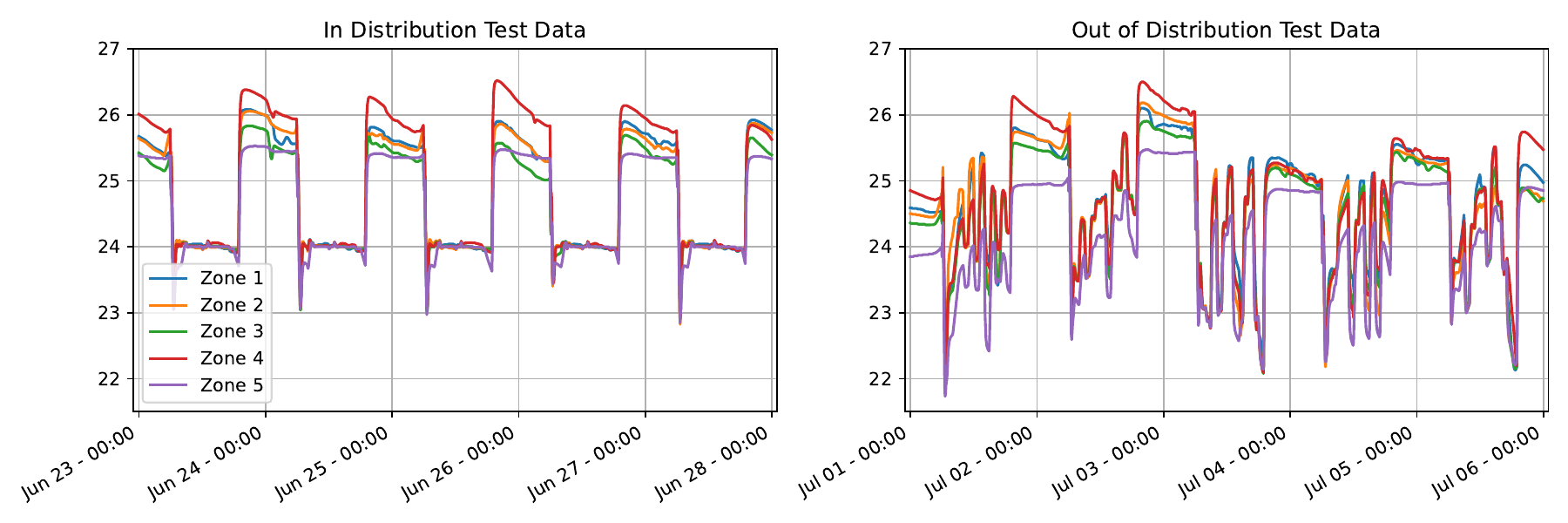}
    \caption{Typical Operation (Left) vs. Excited Setpoints (right) Thermal Zone Data}
    \label{fig:id_vs_ood}
\end{figure}

The data was generated during cooling season, representing a simulated month of operation in July. The zone cooling setpoints were set at $24^\circ C$ during occupied hours and $30^\circ C$ during unoccupied hours to emulate typical building operation. We also simulated two weeks of ``excited'' building data, where the cooling setpoints in each zone were randomly varied between $22^\circ C$ and $26^\circ C$ to improve excitation for system identification, see Figure~\ref{fig:id_vs_ood}.

These two datasets enable evaluation of two distinct modeling tasks:
\begin{enumerate}
    \item \textbf{In-Distribution (ID): }Given training data from typical operation, with what accuracy (e.g., root mean square error (RMSE)) can the models predict an unseen period of similar behavior?
    \item \textbf{Out-of-Distribution (OOD): }Given training data from typical operation, how accurately can the models extrapolate to behavior not seen in training (i.e., excited setpoints)?
\end{enumerate}

\section{RESULTS}

\subsection{System Identification Performance}\label{ssec:id_perf}

In this section, we evaluate the system identification performance of the resulting models using RMSE. The agents do not have access to either the ID or OOD test sets during training, and therefore cannot directly optimize against these metrics. Instead, they are provided only with a validation set drawn from the typical operation dataset (ID). RMSE results for all produced models are reported in Table~\ref{tab:rmse_results}.

\begin{table}[h!]
\centering
\caption{RMSE Results by LLM, Effort, and Prompt Style [ ID / OOD ]}
\begin{tabular}{lccccc}
\toprule
Approach 1  & Haiku & Sonnet (Low) & Sonnet (High) & Opus (Low) & Opus (High)\\
\midrule
Minimal      & $0.172$ / $0.773$ & $0.042$ / $0.511$ & $0.052$ / $1.453$ & $0.049$ / $0.917$ & $0.047$ / $0.997$  \\
Intentional  & $0.058$ / $1.003$ & $0.044$ / $0.955$ & $0.127$ / $0.819$ & $0.072$ / $1.153$ & $0.051$ / $1.061$  \\
Prescriptive & $1.232$ / $1.143$ & $0.074$ / $0.555$  & $0.135$ / $0.625$ & $0.045$ / $1.102$ & $0.118$ / $0.911$  \\ 
\toprule
Approach 2 \\
\midrule
Minimal      & $0.128$ / $1.47\textrm{E}12$ & $0.061$ / $2.217$ & $0.095$ / $2.022$ & $0.129$ / $1.921$ & $0.137$ / $1.080$\\
Intentional  & $0.086$ / $0.830$ & $0.107$ / $1.831$ & $0.069$ / $6.78\textrm{E}8$ & $0.139$ / $1.802$ & $0.154$ / $3.538$ \\
Prescriptive & $0.167$ / $0.936$ & $0.092$ / $1.226$ & $0.088$ / $2.087$ & $0.130$ / $1.631$  & $0.107$ / $1.421$ \\
\end{tabular}
\label{tab:rmse_results}
\end{table}


All agents were able to generate models that achieved high accuracy ($\sim 0.1^\circ$C RMSE) on in-distribution data, with the exception of the Approach 1 Haiku agent using the prescriptive prompt. The in-distribution errors in Table~\ref{tab:rmse_results} suggest that the prescriptive prompt slightly degraded performance. Examination of the model reports indicates that these agents typically terminated early, before reaching the maximum of five iterations, as the prescriptive prompt included convergence criteria that were satisfied prematurely.

In Approach 1, the Haiku agent with the prescriptive prompt made a significant programming error which created a cascade of modeling difficulties the agent could not overcome. The training code the agent wrote marked each data column which included the sub-string "temp" as a state to be predicted, which massively increased the complexity of the modeling task. The other two notable results in Table~\ref{tab:rmse_results} are the two extraordinarily large errors on OOD predictions in Approach 2. These agents generated models with short prediction horizons, resulting in unstable or divergent predictions. Due to the absence of OOD data during validation, the agents were unable to identify or mitigate this failure mode during model development.

\subsection{Agent Execution Cost}

\begin{figure}[h!]
    \centering
    \includegraphics[width=1\linewidth]{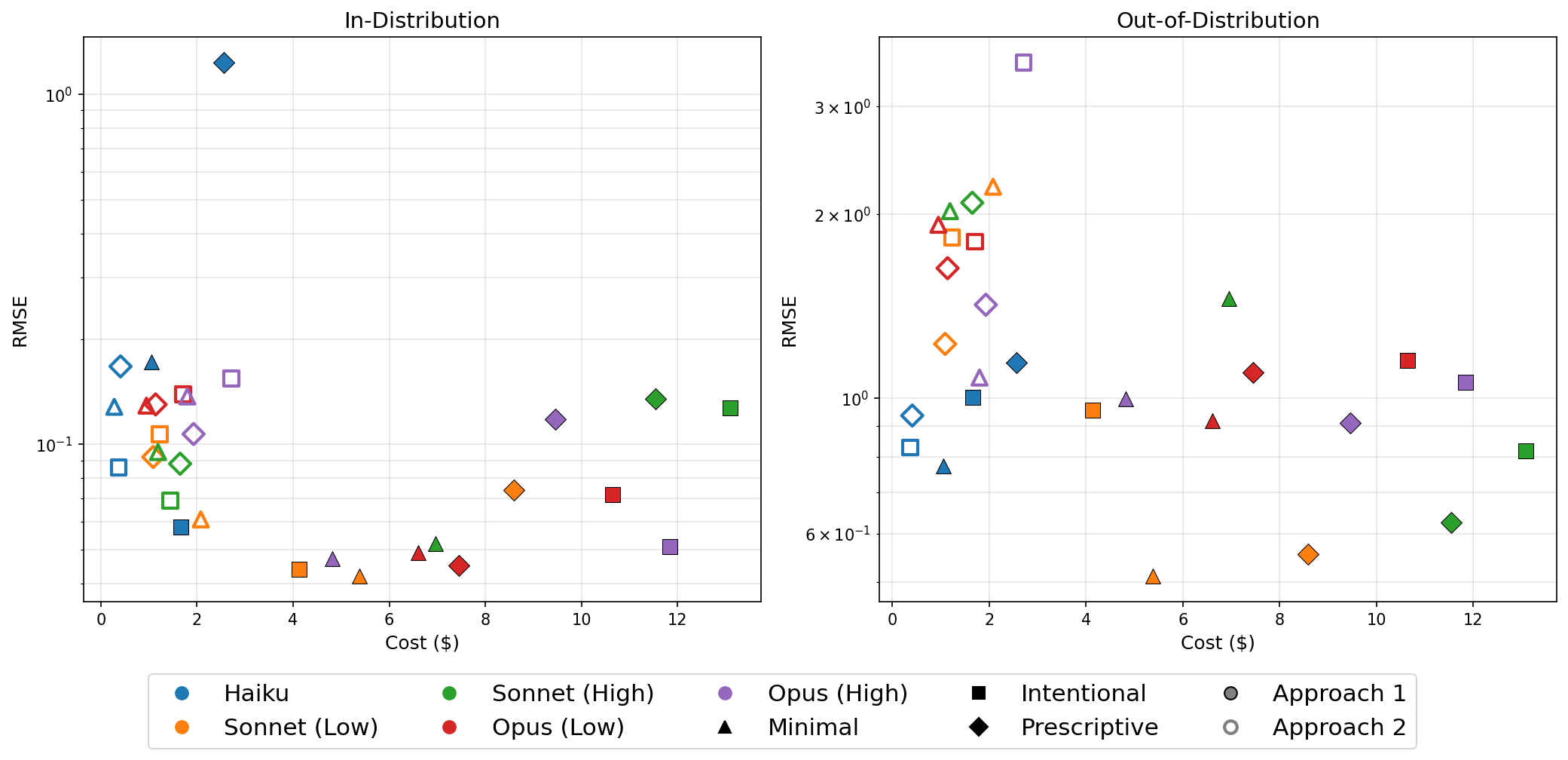}
    \caption{Cost vs. Performance for building thermal modeling}
    \label{fig:pareto_cost}
\end{figure}

Each experiment was individually tracked for token usage / cost. In Figure~\ref{fig:pareto_cost} we present a scatter plot comparing the cost to run the experiment against the resulting performance.

Figure~\ref{fig:pareto_cost} shows that Approach 1 is significantly more expensive than Approach 2, on the order of five times higher cost. This is expected, as agents in Approach 1 must construct the full training pipeline, whereas agents in Approach 2 operate within an existing framework. While Approach 2 agents process more input code, most models price output tokens at approximately $5\times$ the cost of input tokens, leading to higher overall cost in Approach 1.

In terms of accuracy, we observe that, excluding the Haiku agent with the prescriptive prompt, models developed using Approach 1 generally achieve lower RMSE. On average, excluding this outlier, Approach 1 yields an approximate $20\%$ reduction in RMSE when comparing equivalent agents and prompt styles.

Due to the absence of out-of-distribution (OOD) validation data, we do not observe a strong correlation between agent size, cost, complexity, and OOD performance. To further investigate this behavior, we introduce an additional evaluation focused on OOD generalization in Section~\ref{ssec:ood_ref}.



\subsection{Out of Distribution Refinement}\label{ssec:ood_ref}

The initial experiments were capped at five model iterations due to time and token constraints. While the models were all able to find a good model for in distribution behavior, the out of distribution performance was not sufficiently explored. We selected the prescriptively prompted agent from each model category and provided it with the followup prompt:
\begin{quote}
    Using the initial prompt provided, and the final report from the previous experiments, continue training thermal models focused on the out of distribution dataset. Continue iterating for a maximum of 10 more iterations, or until performance converges.
\end{quote}

\begin{figure}
    \centering
    \includegraphics[width=0.7\linewidth]{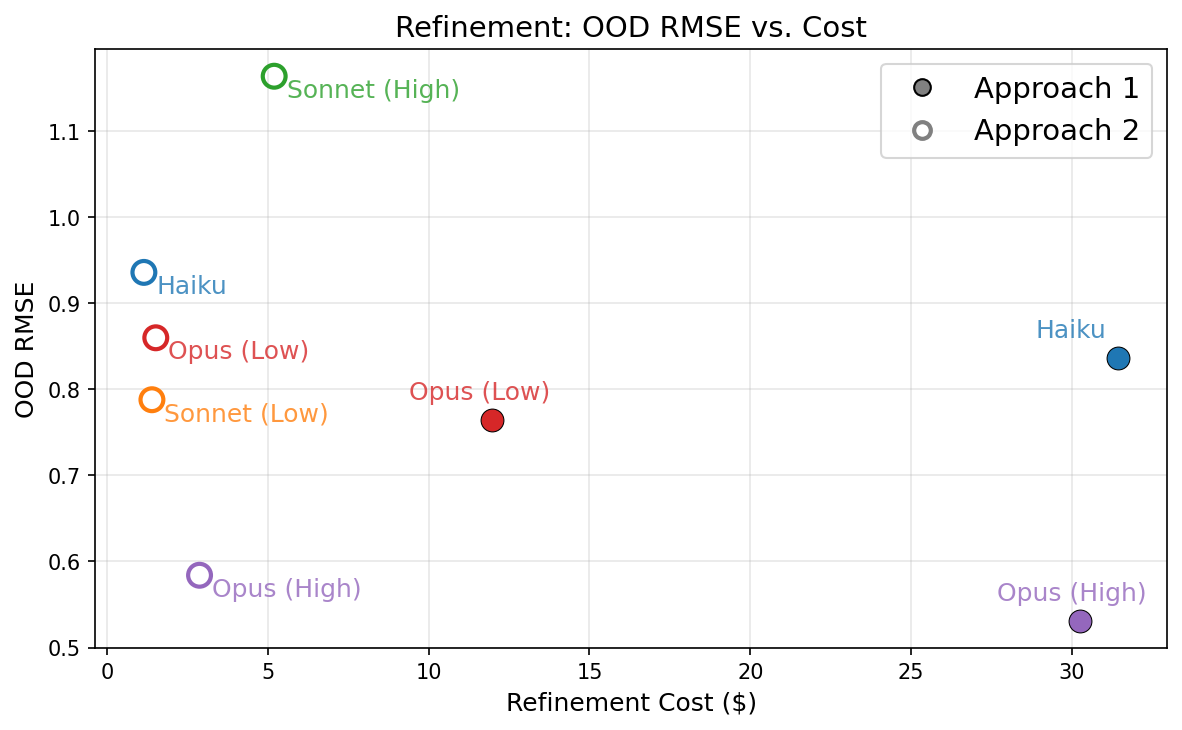}
    \caption{Performance of resulting thermal models by agent type and approach}
    \label{fig:pareto_refined}
\end{figure}

In addition to further iterative refinement, we provide the agents with an out of distribution dataset so the agent can check if the models are improving. The results reported are generated from a secondary excited dataset that is not used during training. The results of the refinement experiments are shown in Figure~\ref{fig:pareto_refined}.

Figure~\ref{fig:pareto_refined} omits results for Approach 1 using Sonnet (Low) and (High). These agents produced models with significantly lower RMSE than the others; however, inspection of their generated code revealed that they had trained on the provided out-of-distribution (OOD) test data. While this behavior was not explicitly prohibited in the prompt\footnote{\url{https://github.com/EladMichael/agentic_sysid_prompts/blob/main/OffTheShelf/prescriptive/prompt.txt}}
, the use of the designated ``train.csv'' file for training was specified. Notably, none of the other agents utilized the OOD test data in this manner. We discuss related recommendations in Section~\ref{sec:observations}.

Excluding these Sonnet agents, Figure~\ref{fig:pareto_refined} shows that Approach 1 incurs significantly higher token costs, but achieves approximately a $10\%$ reduction in RMSE compared to Approach 2. We also observe that Opus, the most capable model in the Anthropic suite, attains the lowest RMSE values among the evaluated configurations.


\subsection{Trust and Report Quality}

In each prompt, the agents were instructed to create a final report for the user. The reports were to include a summary of the models at each iteration, what had changed from the previous iteration, and why those changes were made. For incorporating these agents into scientific and multi-step workflows, it is imperative that the users understand what choices the agents made, why those choices were made, and the impact of them. Without this information the user cannot audit the result, explain the work to others, or implement the results effectively in larger workflow. 

\paragraph{Strong Reports:} Opus 4.6 (High / Low) -- Reports were concise across all prompts and approaches (averaging 200-300 lines). Reports contained dataset descriptions, model choices, reasoning, iteration summaries with clear reasoning. Some development choices made were not fully explained. Final results are succinct and clear, with recommendations for next steps. Full report examples are provided in the same repository as the prompts\footnote{\url{https://github.com/EladMichael/agentic_sysid_prompts}}.

\paragraph{Adequate Reports:}  Sonnet 4.6 (High / Low) -- Slightly more verbose, 300-400 lines on average. Some hallucinated dataset details (claimed the data was from an EnergyPlus model in one case, or in another said "Energy Plus or Similar"). Did not explain reasoning as well, for example when changing training parameters the agent provided this iteration summary:
\begin{quote}
    Dropout $= 0.2$ and hidden size $= 256$ increased dev loss. On 17 days of training data, model capacity is not the bottleneck -- regularisation is.
\end{quote}
This implies that the agent determined this iteration had overfit the data. But no details are given on the followup to the detection, i.e. what is the correct size to avoid overfitting? No followup iteration reports mention overfitting. 

\paragraph{Weak Reports:} Haiku -- Reports tend to be significantly longer (2-5x Opus report lengths). Reports tend to have redundant sections, for example "Column Classification" and "Column Reference" as well as "Key Findings and Insights" as well as "Key Learnings and Methodologies". Reports are also significantly noisier, with more lists, embedded icons (green check marks, yellow caution signs, red crosses). In the author's opinion, building thermal modeling may not consistently exceed Haiku's problem solving ability; but the task of explaining these multi-step evidence based decision exceeds the ability of Haiku.

\section{OBSERVATIONS ON AGENTIC RESEARCH}\label{sec:observations}

In this section we share observations when deploying agents, commonalities across the modeling choices they made, and issues observed. 

\paragraph{The Confidence Trap} Large Language Models, and by extension AI agents, are notoriously overconfident~\cite{sun2025large}. Often from one iteration to the next the agent will change 5-6 configuration parameters, observe an increase or decrease in the resulting RMSE, and declare a single one of those parameter changes "definitively proven" to be beneficial or harmful. In another case, in Approach 2, an agent would tune the hyper-parameters of an MLP, swap in a GRU architecture, observe an increase in RMSE and declare GRUs an insufficient architecture for this implementation. This neglects the fact that the hyper parameters had been tuned on a different architecture.

\paragraph{Technical Debt} In Approach 1, the Haiku agent used LSTM models, with all other agents using GRU models. In Approach 2 the agents experimented more widely with architecture, utilizing GRU, MLP, and NSSM architectures. Switching between different architectures in Approach 2 was comparatively trivial, requiring only a short edit in a configuration file from "mlp" to "gru". In Approach 1 however, the agents had to generate the entire model from scratch, which led to none of the agents in Approach 1 changing architecture once they had decided on an approach. 

\paragraph{Parameter Count} Agents in Approach 1 generated models that were typically an order of magnitude larger than the models generated in Approach 2 (Approach 1 average: 216k , Approach 2 average: 25k). The toolkit used for Approach 2 had no support for encoder-decoder architectures, which was a popular choice in Approach 1, and these architectures involve significant parameter counts.
\paragraph{Training on Test} As discussed in the previous section, the Sonnet (Low) and (High) agents in Approach 1 used the test data for training when not explicitly forbidden from doing so. It is the authors recommendation that the test data be entirely absent from the agentic context, and if validation is required, providing a tool which scores the prediction against the test data without exposing it.
\paragraph{Modeling Mistakes} There was a relatively large quantity of code generated in this work, not all of which was manually reviewed, but some clear modeling mistakes were caught by the authors. The Haiku agent in Approach 1 made a significant modeling error as discussed in Section~\ref{ssec:id_perf}, identifying controls and disturbance columns as states to be predicted. In Approach 2, the Haiku agent made two separate physical modeling mistakes, marking the gradient w.r.t. VAV Air Flow positive (more air flow should \emph{decrease} zone temperature in a cooling only building) and marking the gradient w.r.t cooling setpoint negative. In addition, the Sonnet (Low) agent included the controls of all zones in every zones' gradient mapping, i.e. the thermal state of Zone 1 was coupled to the VAV Supply Air Temperature of zones $2,3,4,5$. While this is not technically incorrect, there is weak thermal coupling between zones, this is a overly powerful coupling of the states to the controls in other zones. 

\section{DISCUSSION \& CONCLUSION}

In this work, we present a case study of using agentic AI to create and iteratively refine a building thermal model. We presented two methods: agentic AI ``off the shelf'' and with a custom toolkit. We lay out in Section~\ref{sec:methodology} the questions we set out to answer, and reiterate them with our findings here.

\paragraph{For a multi-step research problem, what can an agentic system achieve without custom tooling or fine-tuning?} Without custom tooling, the agentic systems with high capability LLMs matched or exceeded the same systems with custom tooling. The agents with the custom tooling had more reliable experiment tracking and plotting tools, but those were not part of the prompt request and thus are not considered a mark against the off-the-shelf system.

\paragraph{What level of prompt design is required to obtain reliable results?} Very little prompt engineering is required for good results, \emph{provided the agent has a validation script}. See Figure~\ref{tab:rmse_results} for a comparison of prompt styles with resulting RMSE. We found minimal evidence to suggest prescriptive or intentional prompting improves behavior over minimal prompting, even in documentation or communication of results. We had two cases of agents training on test data, which may have been influenced by an ambiguous prompt, but this is easily mitigated by removing test data from the agent's workspace. 

\paragraph{To what extent do custom tools improve agent performance?} It depends on the needs of the user. For an exploratory research question, or method validation, an off the shelf agent will likely suffice. However it is worth building tools if the user needs a system which is extensible over time, well documented, and needs to be explainable to other people.

\paragraph{How can agentic systems be incorporated into a research workflow while preserving user understanding?} Asking the agent to produce reports that justified the decisions made was effective, particularly with more powerful agents. Opus consistently delivered higher quality reports that were shorter, more readable, and just as informative or more than Sonnet and Haiku. The most useful aspect for trust building in our work was the reproducibility of the results: ensuring that the model weights from the various iterations were saved and compatible with our validation scripts. In addition, tools can be included which allow the agent to evaluate performance on the test data without directly including it in the agent's workspace. 

As agentic AI continues to develop, researchers will continue to iterate on new strategies for co-research with agentic collaborators. There will likely be tasks that agents are extraordinarily capable at, and those which are difficult for agentic systems. We look forward to furthering our understanding of how best to integrate agentic AI into research, and where we can use the incredible capabilities of this novel technology.

\bibliographystyle{apacite}
\bibliography{references}

@article{buyya2026agentic,
  title={Agentic Artificial Intelligence (AI): Architectures, Taxonomies, and Evaluation of Large Language Model Agents},
  author={Buyya, Rajkumar and others},
  journal={arXiv preprint arXiv:2601.12560},
  year={2026}
}

@book{bond1988readings,
  title={Readings in distributed artificial intelligence},
  author={Bond, Alan H and Gasser, Les},
  year={1988},
  publisher={Morgan Kaufmann}
}

@inproceedings{zheng2025automation,
  title={From automation to autonomy: A survey on large language models in scientific discovery},
  author={Zheng, Tianshi and Deng, Zheye and Tsang, Hong Ting and Wang, Weiqi and Bai, Jiaxin and Wang, Zihao and Song, Yangqiu},
  booktitle={Proceedings of the 2025 Conference on Empirical Methods in Natural Language Processing},
  pages={17744--17761},
  year={2025}
}

@article{wei2025ai,
  title={From ai for science to agentic science: A survey on autonomous scientific discovery},
  author={Wei, Jiaqi and Yang, Yuejin and Zhang, Xiang and Chen, Yuhan and Zhuang, Xiang and Gao, Zhangyang and Zhou, Dongzhan and Wang, Guangshuai and Gao, Zhiqiang and Cao, Juntai and others},
  journal={arXiv preprint arXiv:2508.14111},
  year={2025}
}

@article{boiko2023emergent,
  title={Emergent autonomous scientific research capabilities of large language models},
  author={Boiko, Daniil A and MacKnight, Robert and Gomes, Gabe},
  journal={arXiv preprint arXiv:2304.05332},
  year={2023}
}

@article{tang2025ai,
  title={Ai-researcher: Autonomous scientific innovation},
  author={Tang, Jiabin and Xia, Lianghao and Li, Zhonghang and Huang, Chao},
  journal={arXiv preprint arXiv:2505.18705},
  year={2025}
}

@article{hu2025autocontrol,
  title={AutoControl: An end-to-end fully automated workflow for control design of building energy systems},
  author={Hu, Ziqi and Li, Mingchen and Tang, Hao and Wang, Zhe},
  journal={Energy},
  pages={138329},
  year={2025},
  publisher={Elsevier}
}

@misc{brick,
    title={BrickSchema},
    author={Fierro, Gabe},
    booktitle={GitHub},
    year={2026}
}

@article{jiang2024eplus,
  title={EPlus-LLM: A large language model-based computing platform for automated building energy modeling},
  author={Jiang, Gang and Ma, Zhihao and Zhang, Liang and Chen, Jianli},
  journal={Applied Energy},
  volume={367},
  pages={123431},
  year={2024},
  publisher={Elsevier}
}

@article{xu2025development,
  title={Development of a dynamic multi-agent network for building energy modeling: A case study towards scalable and autonomous energy modeling},
  author={Xu, Weili and Wan, Hanlong and Goel, Supriya and Antonopoulos, Chrissi A},
  journal={Energy and Buildings},
  pages={116712},
  year={2025},
  publisher={Elsevier}
}

@article{jiang2026optagent,
  title={OptAgent: an Agentic AI framework for Intelligent Building Operations},
  author={Jiang, Zixin and Xu, Weili and Dong, Bing},
  journal={arXiv preprint arXiv:2601.20005},
  year={2026}
}

@article{jiang2026bestopt,
  title={BESTOpt: A Modular, Physics-Informed Machine Learning based Building Modeling, Control and Optimization Framework},
  author={Jiang, Zixin and Song, Ruizhi and Li, Guowen and Zhang, Yuhang and O'Neill, Zheng and Wang, Xuezheng and Goldfeder, Judah and Dong, Bing},
  journal={arXiv preprint arXiv:2601.16283},
  year={2026}
}

@misc{deng2025swebenchproaiagents,
      title={SWE-Bench Pro: Can AI Agents Solve Long-Horizon Software Engineering Tasks?}, 
      author={Xiang Deng and Jeff Da and Edwin Pan and Yannis Yiming He and Charles Ide and Kanak Garg and Niklas Lauffer and Andrew Park and Nitin Pasari and Chetan Rane and Karmini Sampath and Maya Krishnan and Srivatsa Kundurthy and Sean Hendryx and Zifan Wang and Vijay Bharadwaj and Jeff Holm and Raja Aluri and Chen Bo Calvin Zhang and Noah Jacobson and Bing Liu and Brad Kenstler},
      year={2025},
      eprint={2509.16941},
      archivePrefix={arXiv},
      primaryClass={cs.SE},
      url={https://arxiv.org/abs/2509.16941}, 
}

@misc{DOERefBuild,
  author = "{Department of Energy}",
  title  = "{Commercial Reference Buildings}",
  howpublished = "\url{https://www.energycodes.gov/prototype-building-models#Commercial}",
  year = {}
}

@article{zaharia2018accelerating,
  title={Accelerating the machine learning lifecycle with MLflow.},
  author={Zaharia, Matei and Chen, Andrew and Davidson, Aaron and Ghodsi, Ali and Hong, Sue Ann and Konwinski, Andy and Murching, Siddharth and Nykodym, Tomas and Ogilvie, Paul and Parkhe, Mani and others},
  journal={IEEE Data Eng. Bull.},
  volume={41},
  number={4},
  pages={39--45},
  year={2018}
}

@article{sun2025large,
  title={Large language models are overconfident and amplify human bias},
  author={Sun, Fengfei and Li, Ningke and Wang, Kailong and Goette, Lorenz},
  journal={arXiv preprint arXiv:2505.02151},
  year={2025}
}

@article{wei2022chain,
  title={Chain-of-thought prompting elicits reasoning in large language models},
  author={Wei, Jason and Wang, Xuezhi and Schuurmans, Dale and Bosma, Maarten and Xia, Fei and Chi, Ed and Le, Quoc V and Zhou, Denny and others},
  journal={Advances in neural information processing systems},
  volume={35},
  pages={24824--24837},
  year={2022}
}

@article{crawley2001energyplus,
  title={EnergyPlus: creating a new-generation building energy simulation program},
  author={Crawley, Drury B and Lawrie, Linda K and Winkelmann, Frederick C and Buhl, Walter F and Huang, Y Joe and Pedersen, Curtis O and Strand, Richard K and Liesen, Richard J and Fisher, Daniel E and Witte, Michael J and others},
  journal={Energy and buildings},
  volume={33},
  number={4},
  pages={319--331},
  year={2001},
  publisher={Elsevier}
}

@article{wetter2014modelica,
  title="{Modelica buildings library}",
  author={Wetter, Michael and Zuo, Wangda and Nouidui, Thierry S and Pang, Xiufeng},
  journal={Journal of Building Performance Simulation},
  volume={7},
  number={4},
  pages={253--270},
  year={2014},
  publisher={Taylor \& Francis}
}

@misc{MBLVAVReheat,
  author = "{Lawrence Berkeley National Laboratory}",
  title  = "{Buildings.Examples.VAVReheat}",
  howpublished = "\url{https://simulationresearch.lbl.gov/modelica/releases/v5.0.0/help/Buildings\_Examples\_VAVReheat.html#Buildings.Examples.VAVReheat}",
  year = {2013}
}

@article{zhang2025automatic,
  title={Automatic building energy model development and debugging using large language models agentic workflow},
  author={Zhang, Liang and Ford, Vitaly and Chen, Zhelun and Chen, Jianli},
  journal={Energy and Buildings},
  volume={327},
  pages={115116},
  year={2025},
  publisher={Elsevier}
}

@inproceedings{michelon2025large,
  title={Large language model interface for home energy management systems},
  author={Michelon, Fran{\c{c}}ois and Zhou, Yihong and Morstyn, Thomas},
  booktitle={Proceedings of the 16th ACM International Conference on Future and Sustainable Energy Systems},
  pages={590--602},
  year={2025}
}

@article{raghavan2025cost,
  title={Cost-optimal residential energy scheduling via a zero-shot LLM agent and model predictive control},
  author={Raghavan, Vangipuram Srinivasa and Giridhar, AV},
  journal={Journal of Building Performance Simulation},
  pages={1--19},
  year={2025},
  publisher={Taylor \& Francis}
}

@article{giudici2025generating,
  title={Generating homeassistant automations using an llm-based chatbot},
  author={Giudici, Mathyas and Sironi, Alessandro and Villa, Ismaele and Scherini, Samuele and Garzotto, Franca},
  journal={arXiv preprint arXiv:2505.02802},
  year={2025}
}

@article{ifargan2025autonomous,
  title={Autonomous LLM-driven research—from data to human-verifiable research papers},
  author={Ifargan, Tal and Hafner, Lukas and Kern, Maor and Alcalay, Ori and Kishony, Roy},
  journal={NEJM AI},
  volume={2},
  number={1},
  pages={AIoa2400555},
  year={2025},
  publisher={Massachusetts Medical Society}
}

@article{lu2024ai,
  title={The ai scientist: Towards fully automated open-ended scientific discovery},
  author={Lu, Chris and Lu, Cong and Lange, Robert Tjarko and Foerster, Jakob and Clune, Jeff and Ha, David},
  journal={arXiv preprint arXiv:2408.06292},
  year={2024}
}

@article{zhou2025autonomous,
  title={Autonomous agents for scientific discovery: Orchestrating scientists, language, code, and physics},
  author={Zhou, Lianhao and Ling, Hongyi and Fu, Cong and Huang, Yepeng and Sun, Michael and Yu, Wendi and Wang, Xiaoxuan and Li, Xiner and Su, Xingyu and Zhang, Junkai and others},
  journal={arXiv preprint arXiv:2510.09901},
  year={2025}
}

@misc{Stackpole_2026, title={Agentic AI, explained}, url={https://mitsloan.mit.edu/ideas-made-to-matter/agentic-ai-explained}, journal={MIT Sloan}, author={Stackpole, Beth}, year={2026}, month={Feb}}

@misc{aws_agentic, title={What Is agentic AI?}, url={https://aws.amazon.com/what-is/agentic-ai/}, author={AWS}, journal={Amazon AWS}, year={2026}}

@misc{Stryker_agentic, title={What is agentic AI?}, url={https://www.ibm.com/think/topics/agentic-ai}, journal={IBM Think}, author={Stryker, Cole}, year={2026}}

\section*{ACKNOWLEDGMENT}

This research was supported by the U.S. Department of Energy through the Building Technologies Office under the Advancing Market-Ready Building Energy Management by Cost-Effective Differentiable Predictive Control project. PNNL is a multi-program national laboratory operated for the U.S. Department of Energy (DOE) by Battelle Memorial Institute under Contract No. DE-AC05-76RL0-1830.

\end{document}